\pdfoutput=1
\documentclass[manuscript,nonacm]{acmart}

\usepackage{booktabs}

\usepackage{array}
\usepackage{makecell}
\usepackage{pifont}

\graphicspath{{figures/}}

\setcopyright{none}
\begin{document}
\raggedbottom

\title{Prelude: AI Scaffolding for High-Stakes Workplace Conversations}

\author{Yuxin Li}
\affiliation{\institution{Northeastern University}\city{Boston}\state{Massachusetts}\country{United States}}
\email{li.y42@northeastern.edu}

\author{Xian Li}
\affiliation{\institution{The Hong Kong University of Science and Technology (Guangzhou)}\city{Guangzhou}\country{China}}
\email{xli359@connect.hkust-gz.edu.cn}

\author{Hang Jiang}
\affiliation{\institution{Northeastern University}\city{Boston}\state{Massachusetts}\country{United States}}
\email{hang.jiang@northeastern.edu}



\begin{abstract}
High-stakes workplace conversations require both knowledge of communication strategies and practice applying them. We present Prelude, a system that guides learners through four preparation steps before they practice a workplace conversation by voice with an AI partner. At each step, the AI coach checks the learner's answer against criteria drawn from Crucial Conversations and asks for revisions when needed. In a between-subjects study ($N=24$), we compared AI-guided preparation with a self-guided worksheet covering the same content. Both groups used the same learning materials, roleplay scenarios, and feedback procedures. On a new scenario completed without further preparation, guided participants scored 3.33 points higher on average (16.08 vs.\ 12.75 out of 20, $p=.027$). Analysis of 48 transcripts revealed three patterns. Guided participants often asked about a colleague's difficulties without explaining their own. On the prepared scenario, the groups differed most at the lower end of the score distribution. In the new scenario, ten of twelve guided participants used strategies they had practiced. Several combined an observation, a tentative interpretation, and a question in their first turn. Our findings show how AI-guided preparation supports the transfer of conversational strategies and how the design of preparation tasks shapes what learners practice.
\end{abstract}

\maketitle

\section{Introduction}

Difficult workplace conversations are common and consequential. Giving critical feedback to a struggling colleague, addressing a friend whose behavior changed after a promotion, raising concerns about workload distribution on a team: these situations involve high stakes, strong emotions, and differing perspectives, yet no party has necessarily done anything wrong. Communication frameworks such as Crucial Conversations~\cite{patterson2012} teach speakers to establish a shared purpose and work through a problem together. Applying a framework in practice is harder than understanding it in principle.

Prior work on communication training has focused on the practice phase, studying how to simulate conversations and how to give feedback during or after them. The phase before practice has received less attention. Bradley and Campbell~\cite{bradley2016managing} divide a difficult workplace conversation into three phases: preparation, the conversation itself, and reflection afterward, and argue that the strategic decisions are concentrated in the first. Two lines of learning research explain why. Mayer's pre-training principle~\cite{mayer2009, mayer2002} shows that introducing components before whole-task complexity improves outcomes. Zimmerman's self-regulation model~\cite{zimmerman2002} identifies a forethought phase of goal setting and planning that precedes productive practice. Preparation also decides whether the conversation happens at all. Employees who stay silent about workplace concerns most often do so out of fear of being seen negatively~\cite{milliken2003exploratory}, a judgment they reach before speaking to anyone. Maheshka et al.~\cite{maheshka2026} found that people who spent a few minutes preparing for a difficult conversation with a chatbot were more likely to hold that conversation in real life over the following week.

Large language models (LLMs) have made it possible to practice these conversations with a simulated partner. Shaikh et al.~\cite{shaikh2024rehearsal} demonstrated this with Rehearsal: simulated conflict practice grounded in communication theory doubled participants' use of cooperative strategies in a subsequent live conflict. Lin et al.~\cite{lin2024imbue} tested whether real-time coaching during practice could push the effect further in IMBUE, adding per-turn feedback based on DEAR MAN; skill mastery improved and transferred to a new situation, though self-efficacy and emotion reduction did not. These results establish that both simulated practice and pre-conversation preparation can change behavior, but they leave open how the form of preparation affects the conversation that follows. Rehearsal and IMBUE used passive preparation (a tutorial video and a written summary); Maheshka et al.\ measured whether the conversation happened, not how it was conducted.

We present Prelude, a system that implements interactive, quality-gated preparation as a component of communication training. Before entering a simulated roleplay, participants work through a structured preparation sequence grounded in the Crucial Conversations framework. An LLM-based agent guides them through identifying mutual purpose, separating facts from interpretations, examining assumptions, and drafting a tentative opening statement. The agent evaluates each response against step-specific criteria and does not advance until the response meets them. For example, when asked to describe an observable event, a learner might write, ``I just want to talk to Mia.'' The coach asks what Mia did that someone else could have observed. In the worksheet, the same answer is saved and the learner can move on. During the voice roleplay itself, this interactive guidance is no longer available, though both conditions retain access to a STATE framework reference and conversation tips.

We evaluated Prelude in a between-subjects study with 24 participants. One group worked through four steps with the AI coach. The other completed the same steps on a self-guided worksheet. Both groups received the same learning materials, roleplay scenarios, and feedback procedures. Each participant completed a second, unprepared scenario to test transfer. We ask two research questions:

\begin{quote}
\textbf{RQ1:} How does AI-guided preparation affect self-efficacy and conversational skill compared to self-guided worksheet preparation?
\end{quote}

\begin{quote}
\textbf{RQ2:} What behavioral patterns emerge from each preparation approach, and what do they reveal about AI-scaffolded skill development?
\end{quote}

Guided participants scored higher on the second scenario, which they completed immediately after the first without further preparation (16.08 vs.\ 12.75 out of 20, $p=.027$, $r=-.53$). On the prepared scenario the difference was in the same direction but did not reach significance ($p=.082$, $r=-.42$). Qualitative analysis of 48 roleplay transcripts revealed three patterns. First, guided participants often asked about their colleague's difficulties before raising their own. Some never explained how the situation affected them. Second, on the prepared scenario, the four lowest guided scores averaged 12.25 against 7.75 for the worksheet, while the four highest scores averaged 17.50 in both groups. Third, ten of twelve guided participants used elements of the STATE framework in the new scenario. Several adapted the entire opening they had practiced to a different colleague and problem in their first turn.

We contribute:
\begin{enumerate}
    \item \textbf{Prelude}, a system that combines AI-guided preparation with voice-based workplace roleplay. Among the 11 systems compared in Table~\ref{tab:comparison} (Appendix~\ref{app:comparison}), only Prelude uses the quality of each answer to decide whether the learner can move to the next step.
    \item \textbf{A between-subjects evaluation} ($N=24$) showing higher conversational performance on a new scenario after AI-guided preparation than after a content-matched worksheet.
    \item \textbf{An analysis of 48 conversations} showing how speakers balanced empathy and self-advocacy, how lower-scoring conversations unfolded in each condition, and how participants adapted a practiced opening to a new situation.
\end{enumerate}

\section{Related Work}

\subsection{Communication Frameworks for High-Stakes Conversations}

Several communication frameworks provide structured strategies for conversations marked by strong emotions and divergent perspectives. Dialectical Behavior Therapy's DEAR MAN skills~\cite{linehan1993} teach assertive communication through a sequence of describing, expressing, asserting, and reinforcing. Nonviolent Communication~\cite{rosenberg2003} structures expression around observations, feelings, needs, and requests. The Learning Conversation model~\cite{stone1999} frames difficult conversations as having three layers: what happened, feelings, and identity.

In the conflict resolution literature, the Interests-Rights-Power (IRP) framework~\cite{ury1988} categorizes dispute resolution into reconciling underlying interests, appealing to standards of legitimacy, or exercising coercive power. Brett et al.~\cite{brett1998} extended IRP by documenting how reciprocation of contentious strategies produces conflict spirals that are difficult to reverse. In our scenarios, the speaker often has to find out whether a dispute exists in the first place. A friend has stopped answering messages since a promotion. The silence is observable. Its meaning is still in question.

Crucial Conversations~\cite{patterson2012} addresses discussions where stakes are high, opinions vary, and emotions run strong. Three parts of the framework speak directly to this uncertainty. Mutual Purpose asks speakers what they want for themselves, the other person, and the relationship. Story Types help them examine the account they have constructed from the facts. STATE gives them a way to test that account in conversation. Speakers share their facts, tell their story, ask for the other person's view, talk tentatively, and encourage testing. We used these components to design the preparation exercise.

\subsection{AI Systems for Difficult Conversation Support and Training}

\paragraph{AI-mediated communication} Several systems intervene during or after a difficult exchange. Yang et al.~\cite{yang2026socialbuffer} investigated AI-assisted cognitive reappraisal for receivers of difficult workplace emails, finding that positive reframing can reduce negative emotions but risks distorting the sender's intent. Yong et al.~\cite{yong2025poetweaver} developed Poet-Weaver, which generates stylized conversation digests to help people reflect on communication failures in personal relationships after they occur. Baughan et al.~\cite{baughan2024hardconversations} interviewed therapists and couples about design opportunities for supporting hard conversations in close relationships, identifying practices such as building a ``consensual bubble'' before raising vulnerable topics and scaffolding emotional receptivity. 

\paragraph{Roleplay with large language models} Large language models (LLMs) can play the other person in a difficult exchange. Shaikh et al.~\cite{shaikh2024rehearsal} introduced Rehearsal, which grounds LLM-generated roleplay in the IRP conflict resolution framework. In a between-subjects study ($N$=40), participants who trained with Rehearsal doubled their use of cooperative strategies and reduced competitive strategy use by 67\% in an unaided live conflict. However, participants' preparation consisted of a four-minute tutorial video and a written strategy summary. Lin et al.~\cite{lin2024imbue} presented IMBUE, which provides per-turn, just-in-time feedback based on DEAR MAN. In a randomized trial ($N$=86), the simulation-plus-feedback condition improved skill mastery by 17.6\% ($p$=.007, $d$=0.59), and this improvement transferred to a new situation. They did not observe corresponding transfer in self-efficacy or emotion reduction. Feijoo-Garcia et al.~\cite{feijoogarcia2025} combined Nonviolent Communication with LLMs for group-based mediation simulation, though the preparatory phase used lecture-based and text-based materials.

\paragraph{Preparing for practice} Duddu et al.~\cite{duddu2025trucey} built Trucey, an AI coach that prepares users for workplace negotiations through theory-driven advice and role-based rehearsal delivered in a single conversational session. In a between-subjects study ($N$=267) comparing Trucey with a static handbook covering the same theory, Trucey produced the largest reduction in negotiation-related fear, while the handbook rated higher on usability and psychological empowerment. Their interviews suggest that learners value both the comprehensiveness of static material and the rehearsal that only an interactive system can offer. More recently, Kumar et al.~\cite{kumar2026lendanear} built Lend an Ear, a platform where participants practice empathic communication with an LLM conversational partner and receive personalized feedback. In a pre-registered experiment ($N$=968), a brief LLM coaching intervention significantly improved participants' alignment with normative empathic communication patterns.

Maheshka et al.~\cite{maheshka2026} studied preparation on its own. In a pre-registered study ($N=1,371$), people who spoke with a chatbot before a difficult personal conversation were more likely to have it within the following week. We examine how people conduct the conversation once it begins.

Two recent systems address workplace conversations directly. Kimani Cross et al.~\cite{cross2026convodojo} introduced ConvoDojo, which uses Crucial Conversations to guide workplace roleplay. In a three-condition study ($N$=145), participants who received both upfront framework instruction and post-conversation feedback outperformed those with practice alone on an unpracticed second scenario. ConvoDojo presents framework strategies before roleplay. Learners can begin practice without submitting a draft for review. Wu et al.~\cite{wu2026conversationcoach} deployed Conversation Coach, a voice-first system for manager-employee talks, to over 40,000 managers. Their work demonstrates the feasibility of voice-based workplace roleplay at scale, though the study focuses on system architecture and deployment patterns, with scenario configuration as the preparation mechanism. Beyond workplace settings, Shea et al.~\cite{shea2024ace} built ACE, an LLM-based negotiation coaching system that includes structured planning questions before roleplay ($N$=374), and Louie et al.~\cite{louie2026care} developed CARE for counseling microskills training, evaluating transfer across different simulated patients ($N$=94).

Table~\ref{tab:comparison} compares Prelude with ten related systems. ACE asks learners to plan before speaking. ConvoDojo gives them a framework for the conversation and assesses performance in a new scenario. In Prelude, a learner's answer during planning determines what the system does next. A vague observation brings a follow-up question. A concrete one lets the learner advance. Our comparison holds the prompts, roleplay environment, and feedback procedure constant across conditions.

\subsection{Scaffolding, Pre-Training, and Skill Transfer}

In a difficult conversation, speakers have to recall a strategy, find the words to use it, and respond to the other person within seconds. Cognitive load theory~\cite{sweller1988} helps explain why learning a strategy while trying to use it can be difficult. In multimedia learning, Mayer and colleagues~\cite{mayer2009,mayer2002} found that learners understood a complex process better when they first learned about its components. Stress inoculation training~\cite{meichenbaum1985} follows a similar sequence for interpersonal skills, moving from understanding a stressful situation to rehearsing skills and applying them. Zimmerman~\cite{zimmerman2002} describes goal setting and strategic planning as part of the forethought that precedes performance.

Tutoring research highlights the assistance dilemma~\cite{koedinger2007}. Providing a solution can improve immediate performance but leave learners little opportunity to generate one themselves. VanLehn~\cite{vanlehn2011} discusses how tutors can withdraw support as learners gain competence. Chi et al.~\cite{chi2001} show the value of having learners generate their own explanations during tutoring.

In Rehearsal~\cite{shaikh2024rehearsal}, participants used more cooperative strategies in a subsequent live conflict after simulated practice. In IMBUE~\cite{lin2024imbue}, participants received feedback during practice. Skill mastery transferred to a new situation, while self-efficacy and emotion reduction did not. Both studies leave open a question about preparation. Given the same materials and prompts, do learners who revise their answers with feedback use the strategies more effectively in a new conversation than learners who prepare on their own?

\section{System Design}

\subsection{Formative Study and Design Rationale}

We tested an early prototype with 8 participants who were not part of the main study. The prototype had the same three phases as the final system and displayed four numerical scores (1 to 5) after each roleplay. Participants described the scores as judgments of their ability. Some participants who received midrange scores reported feeling discouraged. We removed the scores from the participant-facing interface and replaced them with text that points to specific moments in the transcript. Scores are still generated and stored for analysis.
 
Two further changes came out of the same sessions. One prototype scenario described a general tension between two colleagues with no recent incident behind it. Participants did not know what to say or why the conversation mattered. We replaced it with Picking Up the Slack, in which the participant has been absorbing a colleague's work. Separately, participants who typed during the roleplay lost the rhythm of the exchange, so we added voice input with automatic transcription correction across all phases of the system.

\begin{figure*}[t]
  \centering
  \includegraphics[width=\textwidth]{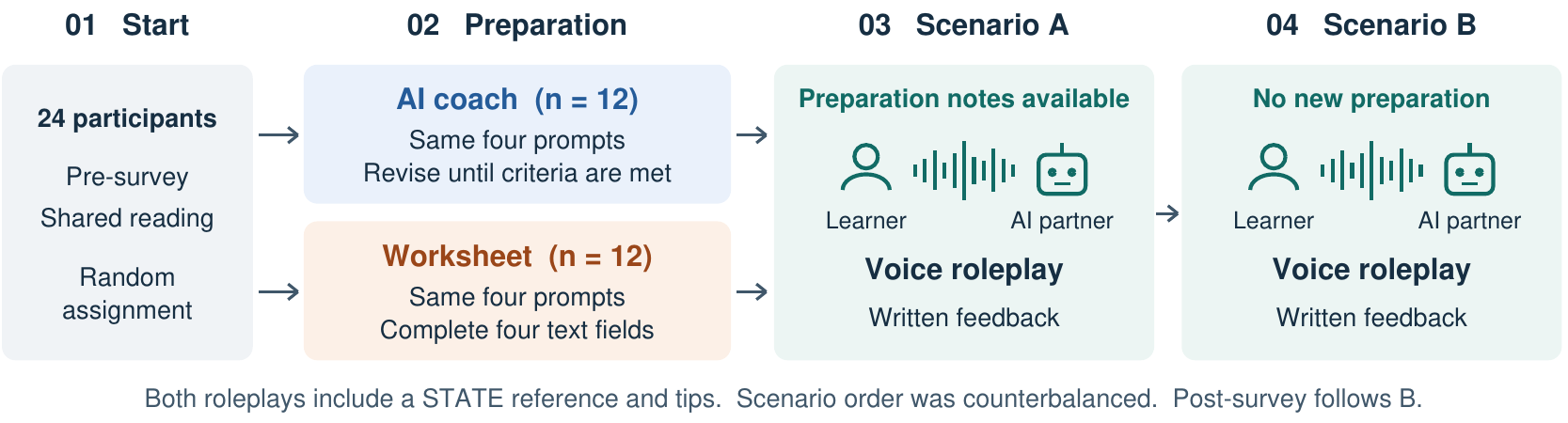}
  \caption{Prelude study procedure. In preparation, the AI coach asked guided participants to revise answers that fell short of the step criteria. Both groups then spoke with an AI partner and received written feedback after each roleplay. The second conversation involved a new partner and topic, with no further preparation.}
  \label{fig:pipeline}
  \Description{Twenty-four participants completed a pre-survey and read the same material. Twelve prepared with an AI coach and twelve with a worksheet. Both groups completed two voice roleplays, each followed by feedback, and a post-survey. Only the first roleplay had preparation notes.}
\end{figure*}

\subsection{System Overview}

\begin{figure*}[t]
  \centering
  \includegraphics[width=\textwidth]{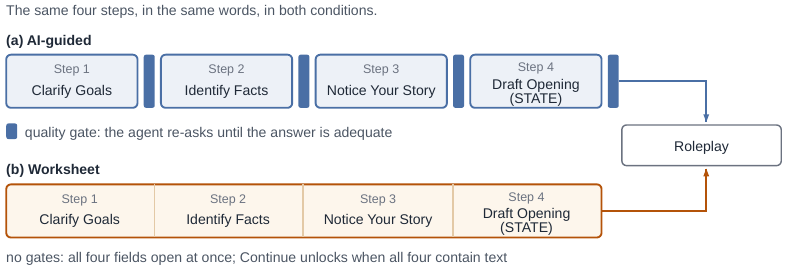}
  \caption{The four preparation steps under each condition. Both conditions
    present the same four steps in the same words. In the guided condition a quality gate sits before each subsequent step and before the roleplay: the agent judges each answer and re-asks until it is adequate. In the worksheet condition all four fields
    are visible and editable from the start, and the Continue button unlocks
    once all four contain any text. Figure~\ref{fig:conditions} returns to one
    step to show what the gate does to a single answer.}
  \label{fig:prepsteps}
  \Description{Two horizontal tracks showing the same four preparation steps,
    Clarify Goals, Identify Facts, Notice Your Story, and Draft Opening using
    STATE. In the upper track, the AI-guided condition, the four steps are drawn
    as separate boxes with a solid bar standing between each consecutive pair,
    marked as a quality gate at which the agent re-asks until the answer is
    adequate. In the lower track, the worksheet condition, the same four steps
    sit inside one continuous panel divided only by thin lines, with no gates;
    a note states that all four fields are open at once and that the Continue
    button unlocks when all four contain text. Arrows from the end of each
    track converge on a single Roleplay box at the right.}
\end{figure*}

\begin{figure*}[t]
  \centering
  \includegraphics[width=\textwidth]{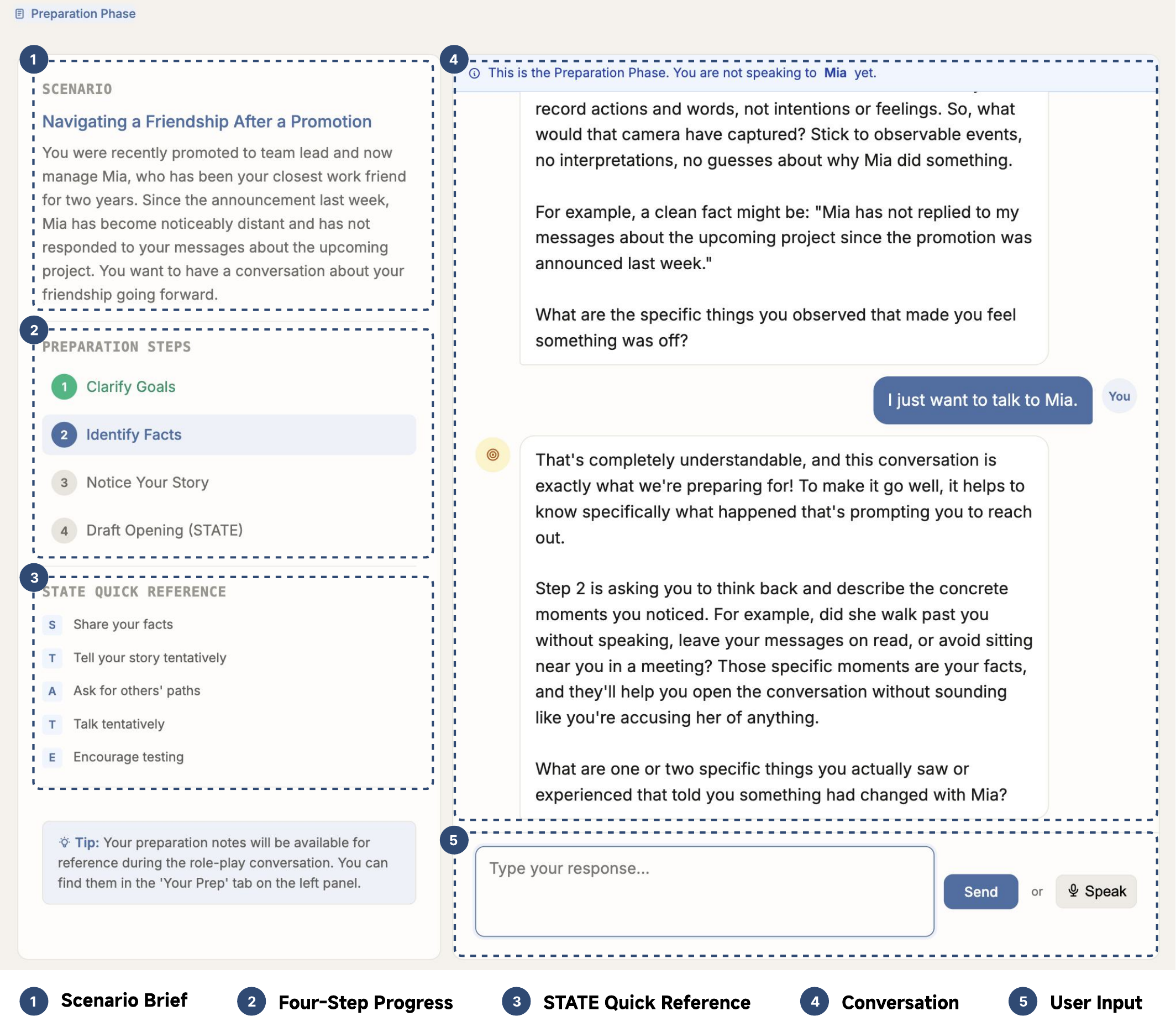}
  \caption{Prelude's preparation interface as participants saw it, captured
    mid-session at Step~2. The left panel holds the scenario brief~(1), the four-step
    progress list with the current step highlighted~(2), and a standing reference for
    STATE, the five-part framing move from Crucial Conversations that Step~4 asks
    participants to draft~(3). The right panel holds the conversation with the
    preparation agent~(4) and an input box that accepts typed or spoken
    responses~(5). Figure~\ref{fig:conditions} returns to the same step to isolate
    what differed between the two conditions.}
  \label{fig:system}
  \Description{A screenshot of the preparation screen, split into two panels, with
    five numbered markers. The left panel shows the scenario brief for a workplace
    conversation with a colleague named Mia, below it a list of four preparation
    steps with the second, Identify Facts, highlighted as the current step, below
    that a quick reference listing the five STATE moves, and at the bottom a tip
    that preparation notes will be available during the roleplay. The right panel
    shows a conversation with the agent: the agent asks the participant to describe
    what a neutral observer with a video camera would have recorded and offers a
    worked example, the participant replies that they just want to talk to Mia, and
    the agent responds by explaining what the step is asking and asking again. At
    the bottom is a text box with Send and Speak buttons.}
\end{figure*}

Prelude is a web application for practicing high-stakes workplace conversations, built on the Crucial Conversations framework~\cite{patterson2012}. A session runs through three phases: Preparation, Roleplay, and Feedback (Figure~\ref{fig:pipeline}). The two conditions differ in how learners prepare. An LLM agent (Claude Sonnet 4.6, Anthropic) takes the participant through four steps drawn from Mutual Purpose, Story Types, and the STATE model, evaluates each answer against a step-specific criterion, and does not release the next step until the answer meets it (Figure~\ref{fig:prepsteps}). The criteria are deliberately low so that they check whether the participant has engaged with the step rather than how well they have done so. For instance, a fact has to name something observable, or a draft opening has to contain all three of its parts. The coach can also offer a revised version of the opening after the learner drafts it. The worksheet condition presents the same four steps, in the same wording and with the same worked example. The difference is that the worksheet's answers are saved but never evaluated, and all four steps are accessible from the start. Figure~\ref{fig:system} shows the guided interface mid-session, Section~\ref{sec:walkthrough} follows one session through all three phases, and Appendix~\ref{app:prep} summarizes the four steps and their advancement criteria.

Both groups practice by voice. Whisper (OpenAI) transcribes the participant's speech in real time. The system sends the transcript to the AI partner and reads the reply aloud using OpenAI TTS. Participants can also use voice input during preparation. The same language model plays the colleague in both conditions. Each colleague starts out guarded and is instructed to respond more openly when the participant shows empathy and raises the issue constructively. We set the difficulty to medium for everyone based on formative testing.

After each roleplay the system produces written feedback naming specific moments: what the participant did that moved the conversation forward, and where a different response was available. It contains no numbers, because formative testing showed that participants read numerical scores as judgments of their ability, not as feedback on a single practice attempt. Per-dimension scores and the persona's attitude shift are generated and stored for analysis but are never shown to the participant.
 
We designed two workplace scenarios. In \emph{Role Transition}, the participant has recently been promoted. Mia, a close friend at work, has grown distant and stopped replying to project messages. In \emph{Picking Up the Slack}, Ethan has missed meetings and left tasks unfinished. The participant has taken on some of his work. Ethan appeared upset when a manager praised the participant in public. The first scenario gives the speaker a change in a friendship to discuss. The second gives the speaker a concrete workload problem to raise.

\subsection{Walkthrough}
\label{sec:walkthrough}

Each participant completes two scenarios in sequence. Scenario A uses the Preparation phase; Scenario B has no additional preparation and tests transfer. We walk through a guided-condition session on the Role Transition scenario.

\begin{figure*}[t]
  \centering
  \includegraphics[width=\textwidth]{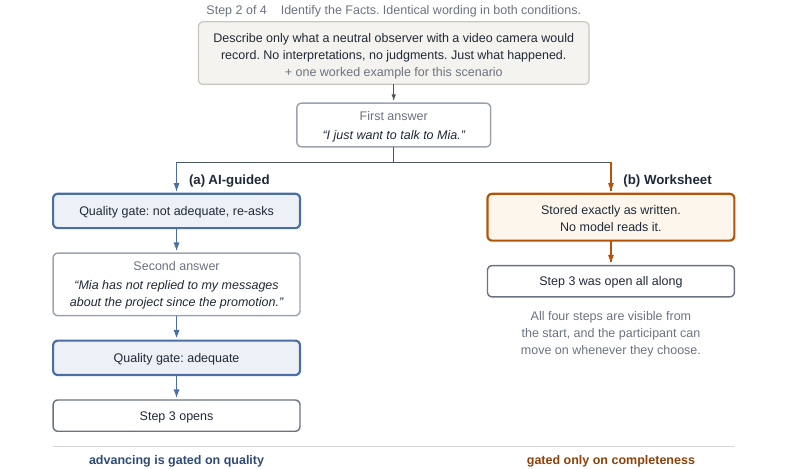}
  \caption{What happens after a participant answers one preparation step,
  illustrated with Step~2, Identify the Facts. Both conditions show the same
  wording and receive the same first answer. In the guided condition an LLM
  agent judges the answer against the step's criteria, finds no observable
  fact, and re-asks; the participant rewrites, the same \emph{quality gate}
  runs again, and only then does Step~3 open. The worksheet condition involves
  no model: the first answer is stored as written for the participant's own
  reference, all four steps are open from the start, and Continue unlocks once
  all four fields contain any text. The exchange is illustrative. The first
  answer is taken from a session log; the second is constructed to show what
  the gate accepts.}
  \label{fig:conditions}
  \Description{A branching flow diagram. At the top, a box holds the Step 2
    instruction, to describe only what a neutral observer with a video camera
    would record, with no interpretations and no judgments, plus one worked
    example; a note above it says the wording is identical in both conditions.
    An arrow leads down to a box holding the participant's first answer, that
    they just want to talk to Mia. The path then forks. On the left, the
    AI-guided condition: a highlighted box reads quality gate, not adequate,
    re-asks; below it a box holds the participant's second answer, that Mia has
    not replied to their messages about the project since the promotion; below
    that a second highlighted box reads quality gate, adequate; and finally a
    box reads Step 3 opens. On the right, the worksheet condition: a single box
    reads that the answer is stored exactly as written and that no model reads
    it, leading directly to a box reading Step 3 was open all along, with a note
    that all four steps are visible from the start and the participant can move
    on whenever they choose. A line at the bottom contrasts the two paths:
    advancing is gated on quality on the left, gated only on completeness on
    the right.}
\end{figure*}

\paragraph{Preparation} The participant opens Prelude and sees the scenario description: Mia has been distant since the promotion. The agent works through the four steps in order. Step~2 shows what the gate does. Asked to describe only observable events, the participant writes ``I just want to talk to Mia.'' The agent does not advance. It restates what the step is asking and re-asks with prompts tied to this scenario, naming the kind of moment that would count: a message left unanswered, or being walked past without a word (Figure~\ref{fig:conditions}a). Step~2 stays active until the participant names something a camera could have recorded. The same exchange in the worksheet condition ends at the first answer: the response is stored, nothing is evaluated, and Continue unlocks once all four fields contain text (Figure~\ref{fig:conditions}b).
During Scenario~A, both conditions can see their preparation notes in a ``Your Prep'' tab. Both conditions also have access to a STATE Quick Reference and conversation tips in a separate tab throughout all roleplays. During Scenario~B, the preparation notes tab displays ``No preparation was done for this scenario,'' but the STATE reference and tips remain available.

\paragraph{Roleplay} The participant enters a voice-based conversation with Mia. Mia starts guarded, expressing that ``things have been different'' since the promotion. If the participant opens with empathy and tentative observations, Mia gradually shares her perspective. If the participant opens with authority or avoidance, Mia remains defensive or disengages.

\paragraph{Feedback} After the conversation ends, the system displays text-based feedback. For example: ``You opened by sharing specific observations about Mia's behavior, which gave her a concrete starting point to respond to. In Turn 4, when Mia became defensive, you shifted to asking about her experience rather than restating your point, which helped the conversation move forward.''

The participant then moves to Scenario B (Picking Up the Slack) with no additional preparation.

\section{Method}

\subsection{Participants}

We recruited participants through institutional channels and LinkedIn postings. The final sample comprised 24 participants (12 per condition). It included 16 university students, 5 working professionals, and 3 university staff or faculty. All were adults aged 18 or older. Four reported that English is not their primary workplace language. Prior familiarity with Crucial Conversations was limited: 8 participants had not encountered the framework, 4 had heard of it, and 12 had read about it. Table~\ref{tab:participants} lists each participant's condition, background, and prior exposure.

\begin{table}[t]
\centering
\small
\caption{Participant information. Condition indicates the preparation each
participant received. CC Familiarity is self-reported prior exposure to the
Crucial Conversations framework (New: had not encountered it; Heard: had heard
of it; Read: had read about it). Prior Training is self-reported experience
with difficult-conversation training of any kind. Scenario A is the prepared
scenario (RT: Role Transition; PS: Picking Up the Slack); each participant
completed the other scenario as the unprepared Scenario B.}
\label{tab:participants}
\begin{tabular}{llllllc}
\toprule
ID & Condition & Gender & Role & CC Familiarity & Prior Training & Scenario A \\
\midrule
P1  & Guided    & M & Student      & Read  & Intermediate & RT \\
P2  & Guided    & F & Professional & Heard & None         & RT \\
P3  & Guided    & M & Student      & Read  & None         & RT \\
P4  & Guided    & F & Student      & Read  & Intermediate & PS \\
P5  & Guided    & M & Staff        & Read  & None         & PS \\
P6  & Guided    & F & Student      & Read  & Intermediate & PS \\
P7  & Worksheet & M & Student      & Read  & Advanced     & RT \\
P8  & Worksheet & F & Student      & Heard & Beginner     & PS \\
P9  & Worksheet & M & Staff        & Read  & Beginner     & RT \\
P10 & Worksheet & F & Student      & Read  & Advanced     & RT \\
P11 & Worksheet & M & Staff        & Read  & Intermediate & PS \\
P12 & Worksheet & F & Student      & New   & None         & PS \\
P13 & Guided    & M & Professional & Heard & Beginner     & RT \\
P14 & Guided    & F & Professional      & New   & Beginner     & RT \\
P15 & Guided    & F & Student      & New   & Beginner     & PS \\
P16 & Guided    & F & Professional      & New   & Beginner     & PS \\
P17 & Worksheet & M & Student      & Heard & Intermediate & RT \\
P18 & Worksheet & F & Professional        & New   & Beginner     & RT \\
P19 & Worksheet & F & Student      & New   & Intermediate & PS \\
P20 & Worksheet & M & Student      & Read  & Intermediate & PS \\
P21 & Guided    & F & Student      & New   & None         & RT \\
P22 & Guided    & F & Student      & New   & Beginner     & PS \\
P23 & Worksheet & F & Student      & Read  & Intermediate & RT \\
P24 & Worksheet & M & Student      & Read  & Intermediate & PS \\
\bottomrule
\end{tabular}
\end{table}

\subsection{Procedure}

We used a randomized between-subjects design to compare guided and worksheet preparation. Each session lasted 45 to 60 minutes and was conducted remotely via Zoom. The procedure had five phases: (1) pre-survey, (2) self-paced reading of Crucial Conversations materials, (3) preparation and Scenario A roleplay with feedback, (4) Scenario B roleplay with feedback (no additional preparation), and (5) post-survey, which included the System Usability Scale. Scenario assignment was counterbalanced: within each condition, six participants received Role Transition as Scenario A and six received Picking Up the Slack. The preparation and roleplay phases are described in Section~\ref{sec:walkthrough}.

\subsection{Measures}
\label{sec:measures}

\paragraph{Self-efficacy (pre/post survey)} We adapted Axboe et al.'s~\cite{axboe2016} 12-item communication self-efficacy scale (SE-12), originally designed for clinical settings, to a workplace context. Seven items were retained with modified wording. Five clinical-specific items were removed. Six new items were added to cover components of the Crucial Conversations framework: sharing facts, mutual purpose, tentative expression, emotional regulation, recognizing assumptions, and encouraging testing. The resulting 13-item scale uses a 1 (very uncertain) to 10 (very certain) response format. Our primary measure was the pre-to-post change score. The full instrument is in Appendix~\ref{app:se}.

\paragraph{Conversational skill (4-dimension score)} After each roleplay, an LLM evaluator (Claude Sonnet 4.6, Anthropic) scored the conversation along four dimensions using a rubric designed by the first author: emotional regulation, strategy usage, mutual purpose, and outcome effectiveness (each 1--5). The composite score (4--20) served as the primary skill measure. We used Scenario~A to assess prepared performance and Scenario~B to assess immediate transfer.
For each conversation, the evaluator received the scenario name and transcript. It received neither the participant's condition label nor their preparation answers. Appendix~\ref{app:rubric} lists the questions for each dimension and the scoring anchors.

\paragraph{Persona attitude shift} The same LLM evaluator classified whether the persona softened, remained unchanged, or hardened during each conversation. This categorical measure was not included in the composite skill score.

\paragraph{System Usability Scale (SUS)} The standard 10-item System Usability Scale~\cite{brooke1996} was administered unmodified after the session.

\subsection{Analysis}

\paragraph{Quantitative} We used Mann-Whitney $U$ tests (two-tailed) for all group comparisons given the small sample and ordinal scores. Effect sizes are reported as rank-biserial correlation ($r$), where negative values favor the guided condition. The strategy usage item rewards the STATE strategies participants practiced during preparation. To see how much of the group difference remained without that item, we summed the other three ratings for each conversation and repeated the two comparisons as a post hoc sensitivity analysis. We also examined the four lowest and four highest scores in each condition descriptively for Scenario~A.

\paragraph{Qualitative} We analyzed all 48 roleplay transcripts (2 per participant) using Reflexive Thematic Analysis~\cite{braun2006,braun2019}. The first author coded all transcripts using a two-layer codebook: Layer A (descriptive codes based on the STATE framework) and Layer B (interpretive codes for how participants handled the exchange). The codebook was refined over four iterations as coding progressed. We examined how speakers established safety before raising an issue. We distinguished a recurring approach from one used only in part of an exchange. For Scenario~B, we examined how participants used STATE when they raised the issue or returned to it later. We looked for descriptions of observable events, tentative explanations, and invitations to give another perspective. We counted each participant once per pattern, whether these moves occurred in one turn or across several turns. We compared selected openings with the participants' Step~4 drafts. In describing when a topic came up, we count each recorded participant message as one turn, including greetings. Quotations follow the transcripts with light punctuation edits.

This study was approved by the university's IRB. All participants provided informed consent.

\section{Findings}

We present quantitative results first (RQ1), then an analysis of how participants conducted the conversations (RQ2).

\subsection{Quantitative Results}

\begin{table}[t]
\caption{Quantitative results across conditions. Mann-Whitney $U$, two-tailed. $r$ = rank-biserial correlation; negative values favor the guided condition.}
\label{tab:quant}
\begin{tabular}{lccccc}
\toprule
Measure & Guided $M$ ($SD$) & Worksheet $M$ ($SD$) & $U$ & $p$ & $r$ \\
\midrule
Self-efficacy change & +14.0 (14.9) & +3.3 (15.6) & 96.0 & .174 & $-$.33 \\
Scenario A skill & 14.67 (2.46) & 11.92 (4.40) & 102.5 & .082 & $-$.42 \\
Scenario B skill & 16.08 (3.00) & 12.75 (3.82) & 110.5 & .027 & $-$.53 \\
System Usability Scale & 86.2 (9.9) & 86.9 (13.3) & 63.5 & .642 & .12 \\
\bottomrule
\end{tabular}
\end{table}

\begin{figure*}[t]
  \centering
  \includegraphics[width=\textwidth]{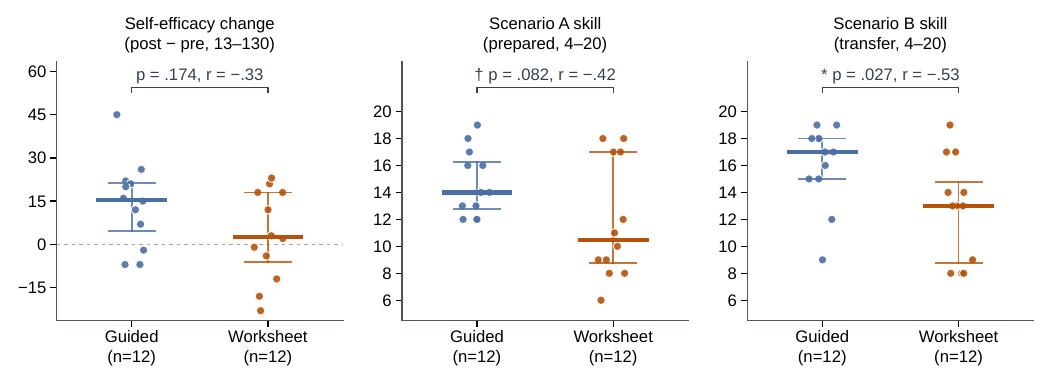}
    \caption{Distribution of the three RQ1 outcome measures by condition. Each point is
    one participant; the thick bar is the median and the thin bars mark the
    interquartile range. Effect sizes are rank-biserial correlations, where a
    negative value favors guided preparation. Table~\ref{tab:quant} also reports usability scores.}
  \label{fig:quant}
  \Description{Three dot plots comparing the guided condition in blue with
    the worksheet condition in orange, twelve participants each, with every
    participant shown as an individual point alongside the group median and
    interquartile range. The first panel plots self-efficacy change from
    pre to post on the SE-13 scale; both groups span a wide range including
    negative values, the guided group sits somewhat higher, and the
    difference is not significant at p equals 0.174. The second panel plots
    Scenario A skill on a 4 to 20 scale; the guided group is more tightly
    clustered around 14 while the worksheet group spreads from 6 to 18,
    with p equals 0.082. The third panel plots
    Scenario B transfer skill on the same scale; the guided group clusters
    near 17 and the worksheet group near 13, a p value of 0.027. The highest scores are 19 and 18 in the prepared scenario and 19 in both groups in the second scenario.}
\end{figure*}

Table~\ref{tab:quant} summarizes the primary outcomes across conditions and Figure~\ref{fig:quant} shows the distribution of individual scores. On Scenario~B, the unprepared transfer scenario, guided participants scored 3.33 points higher on average than worksheet participants ($M=16.08$ vs.\ $12.75$, $U=110.5$, $p=.027$, $r=-.53$). For the prepared Scenario A, guided participants also scored higher ($M$=14.67 vs.\ 11.92), with a smaller difference ($p=.082$, $r=-.42$).

Because scenario assignment was counterbalanced, we also compared the groups within each scenario order. Guided participants scored higher on average in both orders. Among participants who prepared Role Transition, guided scored
13.67 against 11.83 on Scenario~A and 16.67 against 13.17 on Scenario~B; among
those who prepared Picking Up the Slack, 15.67 against 12.00 and 15.50 against 12.33. Each comparison includes six participants per condition. We also compared each participant's scores on the two topics, regardless of order. Mean scores were 13.33 for Role Transition and 14.38 for Picking Up the Slack (Wilcoxon signed-rank test, $p=.103$).

Without strategy usage, the guided group still scored higher on Scenario~B (12.58 vs.\ 9.83 out of 15, $p=.023$, $r=-.55$). On Scenario~A, the corresponding means were 11.33 and 9.42 ($p=.086$, $r=-.42$).

We examined the four dimensions separately to see where the groups differed. On Scenario~A, the largest mean gaps were in emotional regulation (4.17 vs.\ 3.33, $p=.040$) and strategy usage (3.33 vs.\ 2.50, $p=.097$), each about 0.83 points. The gaps were smaller for mutual purpose (3.58 vs.\ 2.83, $p=.086$) and outcome effectiveness (3.58 vs.\ 3.25, $p=.438$).

On Scenario~B, outcome effectiveness showed the largest gap (4.17 vs.\ 3.17, $p=.058$), followed by mutual purpose (4.08 vs.\ 3.17, $p=.034$), emotional regulation (4.33 vs.\ 3.50, $p=.022$), and strategy usage (3.50 vs.\ 2.92, $p=.072$). The evaluator also classified the persona's response separately. Across both scenarios, the persona softened in 22 of 24 guided conversations and 16 of 24 worksheet conversations. In the remaining worksheet conversations, the persona's stance stayed the same in seven and hardened in one.

The self-report measures did not separate the conditions. Self-efficacy increased in both groups on the 13-item survey (range 13 to 130), with a larger mean gain in the guided group (+14.0 vs.\ +3.3 points), but the difference was not significant ($p$=.174). Individual change varied widely in both conditions ($SD$=14.9 and 15.6, wider than the 10.75-point gap between the means), and eight participants ended the session with lower self-efficacy than they started. Usability ratings were high and similar (86.2 vs.\ 86.9). The open-ended responses suggest one reason for this. Asked which part of the session helped most, participants named the feedback (11 of 24) and the roleplay (10 of 24) far more often than the preparation phase (4 of 24), and the two components they named most were identical across conditions. Only two guided participants named the preparation phase, the same number as in the worksheet condition.

Both groups scored higher on Scenario B than Scenario A (guided: 14.67 to 16.08; worksheet: 11.92 to 12.75). The gap between conditions widened from 2.75 points in Scenario A to 3.33 points in Scenario B. To address RQ2, we traced how speakers raised a difficult issue and what happened once their colleague replied. We first examine how speakers balanced their own concerns with their colleague's. We then compare conversations at the lower end of the score distribution and follow participants into the new scenario to see how they adapted their openings.

\subsection{Qualitative Findings}

\subsubsection{Guided Participants Prioritized Empathy Over Self-Advocacy}
\label{sec:needs}

The two groups differed in how they approached a sensitive issue. In our thematic analysis, ten of twelve guided participants showed a pattern of establishing safety before addressing the issue. They asked how the other person was doing, acknowledged an uncomfortable situation, or explained why they wanted to talk in private. Four worksheet participants showed this pattern clearly, and two others used it in parts of their conversations. Other worksheet participants led with a complaint about the colleague's performance. The contrast extended beyond the opening. Guided participants often prioritized understanding the other person while leaving their own needs unstated. Some worksheet participants stated their grievance so forcefully that the two colleagues struggled to discuss what lay behind it.

The clearest evidence comes from Picking Up the Slack, where the participant's personal stake was strongest. The speaker had taken on work that Ethan had left unfinished. P21 (guided, score=19) asked how Ethan felt about the previous day's meeting. When Ethan raised the extra work, P21 replied, ``I didn't pick up your task to take away your credits.'' P21 proposed a daily check-in to divide the tasks. By the end, Ethan knew how P21 wanted to organize their work but had heard little about how covering for him had affected P21.

P5 (guided, score=14) brought up Ethan's late replies and incomplete tasks. When Ethan said he had not asked for help, P5 reassured him, ``I'm not trying to complain, I'm just looking out for your safety.'' P5 went on to explain how much the friendship mattered. In P4's conversation (guided, score=14), the participant asked about missed meetings and offered to help. It was Ethan who named the work P4 had taken on: ``I know you've been picking up some of the slack, I'm not blind to that.'' P4 had offered to listen and help. Ethan acknowledged the extra work in his final reply.

P14 (guided, 18) described the effect of the extra work directly. P14 said, ``It has been a bit challenging for me to keep up with the work demand.'' Ethan replied, ``I didn't ask you to cover for me.'' P14 answered, ``You are right that you did not ask me to, and I totally was happy to.'' The conversation turned back to how the team could help Ethan. P14's attempt at self-advocacy lasted until the first sign of resistance.

Worksheet participants who pressed their grievances showed the opposite imbalance. In the prepared conversation P12 (worksheet, 9) began by asking whether Ethan needed help. After several exchanges P12 said, ``I'm not going to do any of your stuff, and if you are not going to finish them, I will just tell the manager.'' Ethan became defensive, then spoke about difficulties outside work. P12 closed by asking whether the two were on good terms.

P20 (worksheet, score=10) asked why Ethan's behavior had changed, repeatedly telling him that ``your attitude is not helping the organization to grow.'' Ethan replied, ``It kind of feels like you're reading from an HR handbook right now.'' P20 kept asking for a reason. Ethan kept explaining why the question felt like a performance review. The two spent several turns discussing the way P20 had raised the issue.

Other participants combined empathy and self-advocacy in the same opening. P13 (guided) told Ethan, ``And I have been taking up the workload so that the team keeps on going.'' P23 (worksheet) also mentioned taking on work in the first turn. Both asked about Ethan's circumstances. P13, P21, and P23 each scored 19 out of 20 on this conversation, with identical ratings on all four dimensions. The difference lay in how much each speaker told Ethan about their own workload.

This asymmetry traces to how the preparation was structured. The guided agent checked whether the opening invited the other person's perspective but did not check whether the participant had stated their own needs. The framework reinforced this emphasis: of the five STATE components, three govern how the speaker makes room for the other person, and the two that concern the speaker cover what they observed and how they interpreted it, not what the situation has cost them. Mutual Purpose directs attention to a shared goal, and Story Types asks the speaker to distrust their own reading of events. For someone meeting this material for the first time, there is little in it that points toward stating a need. The guided dialogue may also have rehearsed other-orientation before the roleplay began: guided participants spent an average of 15.5 minutes answering an agent that returned repeatedly to Mia's or Ethan's position, while worksheet participants wrote four answers and moved on. The guided dialogue gave participants repeated practice in taking the other person's perspective. Explaining the personal cost of the problem received little practice.

\subsubsection{Guided Preparation Mattered Most for Participants Who Struggled}
\label{sec:distribution}

Guided participants' lowest scores were higher than worksheet participants' lowest scores, while the top performers in both conditions scored the same. We focus on Scenario A here because preparation was directly applied in that scenario; Scenario B transfer is analyzed in Section~\ref{sec:opening}. Ranking participants within each condition, the four lowest guided scores averaged 12.25 (SD=0.50) against 7.75 (SD=1.26) for the four lowest worksheet scores. The four highest averaged 17.50 in both conditions. No guided participant scored below 12; seven of 12 worksheet participants did (Figure~\ref{fig:quant}).

The worksheet condition's lowest performers showed a range of approaches. P24 (worksheet, Picking Up the Slack, score=6) asked Ethan about a look he had given them: ``I saw the way you looked at me from afar. I feel you are uncomfortable and busy with workload.'' When Ethan played down the incident, P24 seemed ready to end the conversation: ``Yeah, alright, it's no problem, I just decided to ask.'' In the next turn P24 brought up having to cover for Ethan. Ethan objected, and P24 ended with ``But you were really slowing us back doing what counts.'' The conversation moved from an offer to drop the subject to a direct accusation in two turns.

P9 (worksheet, Role Transition, score=9) opened by asserting authority: ``I'd like to be your leader. This is an example for the team.'' This framing positioned the participant above Mia at a moment when the two friends were trying to work out how the promotion had changed their relationship. Mia congratulated P9 and offered to handle specific project requests. When P9 asked about her silence, Mia told P9 to focus on the team.

P7 (worksheet, 8) began with a concrete observation about Mia's unanswered messages. Within a few turns the two were arranging to have coffee the following week. P17 (worksheet, 8) started with the coffee invitation and moved on to when to meet and what to wear. By the end they had discussed the logistics of meeting in more detail than the changed relationship.

Guided participants who scored in the lower range had a different problem. Several kept the conversation focused on the relationship but gave their partner little detail about what they wanted to change. P3 (guided, 13) stayed with the relationship but left the incident vague. ``I wanted to talk about something I noticed and better understand your perspective'' was followed by an invitation to say what had happened. Mia had little to go on. Several turns later P3 was still assuring her that her input mattered. Mia replied, ``Collaborative leadership, very professional. I'll make sure to send my feedback through the proper channels.''

P15 (guided, Picking Up the Slack, score=13) opened with specific observations about missed meetings and unfinished tasks. Once Ethan asked what P15 wanted to know, P15 returned to a general invitation: ``I really like to understand your perspective on this.'' Ethan replied that he had been behind and was handling it. P1 (guided, Role Transition, score=12) repeatedly assured Mia that the friendship would survive the promotion. When Mia worried that others would see favoritism, P1 replied, ``You're always my favourite person.'' That reassurance raised a further concern for Mia about what would happen if they disagreed at work. These guided participants scored low, but their conversations still had a recognizable direction. The framework gave them a way to open the conversation and keep it roughly on topic, which the lowest worksheet participants lacked entirely. The difference between a score of 12 and a score of 6 was not skill but structure: even a hollowly applied framework pointed the conversation toward the issue rather than away from it.

For participants who already had strong conversational skills, the preparation method made little difference. P22 (guided, Picking Up the Slack, score=18) produced a specific, empathic conversation with effective use of the STATE structure. P19 (worksheet, Picking Up the Slack, score=18) achieved the same quality through self-directed worksheet preparation. Both scored 18; the AI quality gate did not produce a measurable advantage at this level. The gap was concentrated at the bottom of the distribution. Even when guided participants struggled to adapt to a reply, they had a structure for starting the conversation.

\subsubsection{Guided Participants Transferred a Structured Opening to a New Scenario}
\label{sec:opening}

Scenario B was a new conversation topic with no additional preparation. Guided participants scored significantly higher on this scenario (Section~5.1). The qualitative data shows what this difference looked like in practice: guided participants tended to produce a structured opening in their first turn, while worksheet participants who transferred did so gradually, and several did not transfer at all.

In Scenario B, ten guided participants opened by combining observable facts, a tentative interpretation, and a question within their first turn. P14 (guided, Scenario B=Picking Up the Slack, score=18) named three specific changes, acknowledged the interpretation might be wrong, and invited a response: ``I noticed that a few changes recently, such as not having you in some meetings and some tasks being left incomplete\ldots{} I could be totally reading it wrong, and I'd like to just check in with you.'' P21 (guided, score=19) and P22 (guided, score=17) opened with the same structure, citing specific observations from the scenario and framing them tentatively. P21 referenced the previous day's meeting and asked whether it had been uncomfortable for Ethan. P22 noted reduced communication and unanswered messages before asking whether something had changed. None of these participants had prepared for Scenario B. The structure they deployed came from having practiced the same approach through iterative feedback in Scenario A. What transferred was a way of entering a conversation that participants could use across topics.

Several worksheet participants assembled the same structure over multiple exchanges. P19 (worksheet, Scenario B=Role Transition, score=17) started with a greeting and personal disclosure: ``Hi Mia, I miss talking to you this last week.'' Several exchanges later, P19 introduced vulnerability, and a structured observation did not appear until much later in the conversation: ``When I noticed you not responding to my messages over the last week, it made me wonder how you were doing.'' P18 (worksheet, Scenario B=Picking Up the Slack, score=17) opened with a general check-in: ``Hey Ethan, I noticed you've been not around recently. Is everything okay?'' This was caring but lacked the specific observations that guided participants included in their openings. Both reached good outcomes through a longer path.

P7 and P17 (worksheet, both 8) illustrate how an opening could change course. P7 asked about missed meetings and late replies in the second turn and continued to press Ethan about unfinished tasks. P17 also raised unanswered messages after an initial greeting. When Ethan objected to being monitored, P17 explained that the concern came from a friend. A few turns later, they were discussing a Netflix series. Both had raised a work problem. Only P7 stayed with it. Neither opening combined a specific observation, a tentative interpretation, and an invitation to respond in the first turn.

Both groups read the same STATE learning materials before their preparation phase. Both groups completed a preparation exercise on the same four steps. The difference was in what happened during that preparation. Guided participants received feedback on each response and could not advance until the response was adequate. This process required them to practice formulating observations, tentative interpretations, and questions in their own words, multiple times if their first attempt did not meet the threshold. Worksheet participants wrote their responses and moved on. In Scenario B, guided participants often used this structure from the first turn. Some worksheet participants built it gradually, and others never put all three elements together. The third answer to RQ2 concerns the form of transfer: a structured opening that speakers could use before the other person had said a word.

\section{Discussion}

\subsection{AI Scaffolding Trains What the Framework Measures}

AI-guided preparation trained empathy and tentative framing but gave learners little practice in self-advocacy (Section~\ref{sec:needs}). Two factors explain this outcome. First, the preparation prompts checked whether participants considered the other person's perspective but never checked whether participants stated their own needs. Second, the Crucial Conversations framework itself emphasizes the other party's experience: of its five STATE components, three govern how the speaker makes room for the other person. The prompts faithfully implemented the framework, and the opening exercise left self-advocacy out. This problem generalizes: every communication framework emphasizes certain conversational dimensions and omits others, and any training system that implements a framework faithfully will reproduce its coverage pattern. Designers should audit their preparation prompts against the full set of target behaviors before deployment.

Guided participants who prioritized empathy still produced productive conversations. The persona softened in 22 of 24 guided conversations and in 16 of 24 worksheet conversations (Section~5.1). Worksheet participants who led with grievances often reached a dead end. Empathy keeps conversations productive even when the speaker's own needs go unaddressed. When speakers show empathy, conversations appear to go well. This makes the missing self-advocacy harder to detect.

For non-conflict conversations, an explicit self-advocacy prompt is essential. In conflict scenarios the participant has a clear wrongdoing to point to, and assertion follows naturally. In our scenarios neither party has violated a rule, and stating personal cost can feel like accusation. A preparation agent for non-conflict conversations should add a step: ``You have described your observations and how you want to understand the other person. Have you also said what the situation has meant for you?''

\subsection{Preparation Tools Should Adapt Scaffolding to Learner Ability}

The largest difference between the groups appeared among participants who struggled to structure the conversation. On Scenario A (the prepared scenario, scored 4-20), the four lowest-scoring guided participants averaged 12.25 (SD=0.50) while the four lowest-scoring worksheet participants averaged 7.75 (SD=1.26). The four highest-scoring participants in both conditions averaged 17.50 (Section~\ref{sec:distribution}). The quality gate gave weaker participants a structure for getting started. The strongest worksheet participants already had one.

Two recent studies show a consistent pattern. Maheshka et al.~\cite{maheshka2026} found that a brief chatbot conversation raised the rate at which people held a difficult conversation in real life. Duddu et al.~\cite{duddu2025trucey} found that a static handbook rated higher than an AI coach on usability and psychological empowerment. These studies point to different uses for preparation. A brief chatbot exchange was enough to get someone past the decision to speak. For participants who already knew how to begin, a self-paced resource may be more useful than a guided dialogue.

A practical design response is adaptive gating: participants who answer well on the first attempt advance immediately, while vague answers trigger additional scaffolding. VanLehn~\cite{vanlehn2011} argues that scaffolding should fade as competence develops. In a preparation tool, the fading would happen within a single session rather than over weeks. Future training systems should diagnose learner ability before imposing scaffolding, adapting both the amount of support and whether support is given at all.

Building the top of the distribution would require a different mechanism: repeated practice across varied scenarios with personas that resist in different ways. Single-session evaluations cannot test this. Multi-session training systems that combine structured preparation with diverse practice scenarios are a promising direction for future work.

\subsection{Scaffold Timing Shapes What Learners Transfer}

Front-loaded, quality-gated preparation produced a distinctive transfer profile on the unprepared scenario. Ten of twelve guided participants opened Scenario B by combining observable facts, a tentative interpretation, and a question within their first turn, without any additional preparation for that scenario. Worksheet participants who produced similar structure typically needed several exchanges to assemble it, and some never produced it at all (Section~\ref{sec:opening}). Guided participants also sustained their performance beyond the opening: Scenario B composite scores were significantly higher in the guided group (16.08 vs. 12.75, $p=.027$), outcome effectiveness showed the widest gap among the four dimensions (4.17 vs. 3.17), and the persona softened in 22 of 24 guided conversations (Section~5.1). The guided group transferred a structured opening and continued to perform well beyond the opening. Both groups had read the same learning materials and completed the same four preparation steps. The difference was that guided participants had practiced formulating the structure multiple times through iterative feedback, and could reproduce it independently without further coaching. This suggests that quality-checked iterations during preparation drive whether learners can deploy a conversational structure on their own. Both groups received the same preparation content; only the guided group received iterative feedback on each answer.

Scaffold placement appears to shape the form of transfer. IMBUE~\cite{lin2024imbue} coaches participants turn by turn during practice; skill mastery transferred to new situations, but self-efficacy and emotion reduction did not. Our scaffolded interaction ends before practice begins; guided participants transferred both a structured opening from the first turn and sustained execution throughout the conversation. The studies used different frameworks, measures, and populations. Together they raise a question about the timing of feedback. Practicing a complete opening before roleplay may help learners start a new conversation on their own. Coaching during roleplay may help them respond when a partner pushes back.

For designers of training systems, this result suggests that quality-gated exercises before practice can produce transfer that carries over to a new conversation. Future work should combine front-loaded preparation with in-practice coaching and measure which transfer components each contributes. A direct comparison could hold the framework, scenarios, and amount of feedback constant and vary when learners receive it.

\section{Limitations}
\label{sec:limitations}

The 24 participants, including 16 university students, completed both conversations with AI partners in one session. They had access to a STATE reference and tips throughout. We measured immediate performance in a new scenario. Whether participants use these strategies later with colleagues remains an open question.

Guided participants received feedback, revised their answers, and completed the steps in sequence. They also spent longer preparing (15.5 vs.\ 8.8 minutes on average). Within each condition, preparation time showed little correlation with Scenario~A scores (Spearman's $\rho=.00$ for guided, $n=12$, and $\rho=-.01$ for worksheet, $n=10$ because two participants had incomplete timestamps). The study cannot separate the effects of time, feedback, and revision. Without a baseline measure of conversational skill, we cannot tell which learners benefited most.

The rubric rewards some of the strategies participants practiced. We did not validate the LLM scores against independent human ratings. One researcher conducted the thematic analysis.

\section{Conclusion}

We introduced Prelude, a system that makes structured preparation an active, AI-guided component of communication training. In a between-subjects study ($N=24$), guided participants scored 3.33 points higher on average than worksheet participants when they spoke with a new colleague about a different problem without further preparation. Analysis of 48 conversations showed how participants balanced empathy and self-advocacy. Some speakers learned a great deal about their colleague's difficulties while telling the colleague little about their own. On the prepared scenario, the groups differed most at the lower end of the score distribution. In the new scenario, ten of twelve guided participants used elements of the STATE framework. Several adapted the opening they had practiced to a different colleague and problem in a single turn.

We propose three ways to build on this practice. A coach could ask speakers when they plan to raise their own concerns, tailor feedback to their first draft, and give them a second situation in which to try the same approach. Once learners know how to begin a difficult conversation, they can practice what to say when the other person pushes back.

\bibliographystyle{ACM-Reference-Format}
\bibliography{references}

\appendix

\section{Preparation Steps}
\label{app:prep}

Both conditions presented the same four steps in the same order. In the guided condition an LLM agent presented each step, evaluated the response, and withheld the next step until the response met the step criterion. In the worksheet condition all four steps appeared as a static form with free-text fields, in the same wording and with the same worked example, and participants could edit the fields in any order and advance once all four contained text. The criteria differ in strictness because the steps differ in what a correct answer looks like: Steps 2 and 4 have a checkable structure, while Steps 1 and 3 ask the participant to introspect, where the agent can verify that the question was engaged but not whether the answer is right.

\begin{description}
\item[Step 1. Clarify Your Goals.] Participants state what they want on three levels: what they want for themselves, what they want for the other person, and what they want for the relationship. Each sub-question is accompanied by one scenario-specific example. \emph{Criterion for advancing:} the response names a goal rather than restating the situation.

\item[Step 2. Identify the Facts.] Participants describe only what a neutral observer with a video camera would record, with no interpretations and no judgments. One clean factual observation for the scenario is given as an example. \emph{Criterion for advancing:} the response contains at least one observable event rather than an interpretation or a statement of intent.

\item[Step 3. Notice Your Story.] Participants are shown three story patterns from the Crucial Conversations framework, Villain (``they did it on purpose''), Victim (``it is not my fault''), and Helpless (``there is nothing I can do''), and asked whether any of them shapes how they are thinking about the conversation. \emph{Criterion for advancing:} the response engages with the question, whether or not the participant identifies with a pattern.

\item[Step 4. Draft Your Opening.] Participants write an opening statement with three parts: the facts from Step 2, a tentative interpretation, and an invitation for the other person's account. The template given is ``When [objective fact], I found myself thinking [tentative interpretation]. I'd like to understand. What was going on from your side?'' \emph{Criterion for advancing:} all three parts are present. The agent then gives feedback on whether the facts are free of judgment, whether the interpretation is phrased as a possibility, and whether the statement ends with an invitation.
\end{description}

\section{Pre and Post Self-Efficacy Survey}
\label{app:se}

The survey was administered before and after the session. Participants rated how confident they were, right now, in their ability to do each of the following in a difficult workplace conversation, on a scale from 1 (very uncertain) to 10 (very certain).

\begin{enumerate}
\item Identifying the key issues the other person wants to address during the conversation.
\item Expressing respect for the other person's viewpoint and acknowledging their feelings, even when I disagree.
\item Sharing my concerns using specific facts rather than interpretations or accusations.
\item Checking whether my understanding of the situation matches the other person's perspective.
\item Exploring the other person's feelings and concerns about the situation.
\item Identifying common goals that we both care about in the conversation.
\item Expressing my own feelings and thoughts tentatively, rather than as absolute truths.
\item Inviting the other person to share their side of the story.
\item Staying calm and composed even when the conversation becomes tense.
\item Recognizing when I am making assumptions about the other person's motives or character.
\item Finding a way to move the conversation toward a constructive outcome.
\item Ending the conversation with a clear mutual understanding of next steps.
\item Actively inviting the other person to challenge my perspective or point out where I might be wrong.
\end{enumerate}

Items 1, 2, 4, 5, 8, 11, and 12 are adapted from SE-12~\cite{axboe2016} with wording changed for a workplace context. Items 3, 6, 7, 9, 10, and 13 are new and cover components of the Crucial Conversations framework: sharing facts, mutual purpose, tentative expression, emotional regulation, recognizing assumptions, and encouraging testing. Five SE-12 items were removed as clinic-specific or inapplicable to a turn-based voice interface: setting an agenda, listening without interrupting, structuring the conversation, non-verbal behavior, and clarifying what the patient already knows.

\section{Roleplay Scoring Rubric}
\label{app:rubric}

An LLM evaluator scored each transcript on four dimensions. Only the participant's own turns were evaluated, and the evaluator was required to cite a specific participant utterance as evidence for each dimension.

\begin{description}
\item[Emotional regulation.] Did the participant stay calm, avoid escalating, and manage their own emotions when the persona pushed back?
\item[Strategy usage.] Did the participant apply the STATE model (share facts, tell your story tentatively, ask for others' paths, talk tentatively, encourage testing), I-statements, or solution proposals?
\item[Mutual purpose.] Did the participant establish that they also care about the other person's interests, and did they create room for the other person to speak?
\item[Outcome effectiveness.] Did the approach work? Did the persona show understanding, shift position, or move toward resolution?
\end{description}

Each dimension was scored from 1 to 5 against the following anchors, and the four scores were summed to give the composite measure used throughout the paper (range 4 to 20).

\begin{description}
\item[1.] No evidence of skill use; actively harmful communication patterns.
\item[2.] Minimal or inconsistent skill use; some awareness but poor execution.
\item[3.] Moderate skill use; some techniques applied, but not consistently or effectively.
\item[4.] Strong skill use; multiple techniques applied well, with minor gaps.
\item[5.] Expert level; consistent, natural application of the framework throughout.
\end{description}

The evaluator separately classified the persona's trajectory across the conversation as softened (moved from resistant to cooperative), unchanged, or hardened (became more defensive). This classification was recorded with supporting evidence and was not included in the composite score.

\section{Comparison with Related Systems}
\label{app:comparison}

\newcommand{\y}{\ding{51}}
\newcommand{\n}{\ding{55}}
\newcommand{\p}{\ding{115}}

\begin{table}[htbp]
\centering
\footnotesize
\setlength{\tabcolsep}{5pt}
\renewcommand{\arraystretch}{1.2}
\caption{Comparison of Prelude with related communication training systems.
\textit{Workplace}: training scenarios include or target workplace interactions.
\textit{Voice}: spoken learner input and audible partner output during roleplay.
\textit{AI-guided prep.}:
\y\ = interactive preparation with AI feedback and quality-gated progression;
\p\ = AI involvement in preparation without quality-gated progression;
\n\ = no AI interaction during preparation (e.g., static materials, tutorials, or no dedicated preparation phase).
\textit{New-scenario eval.}: learner performance is assessed on a scenario not used during training.}
\label{tab:comparison}

\begin{tabular}{@{}l p{3.8cm} c c c c@{}}
\toprule
\textbf{System}
  & \textbf{Training target}
  & \makecell[c]{\textbf{Voice}}
  & \makecell[c]{\textbf{AI-guided}\\\textbf{prep.}}
  & \makecell[c]{\textbf{Work-}\\\textbf{place}}
  & \makecell[c]{\textbf{New-scenario}\\\textbf{eval.}} \\
\midrule
Trucey~\cite{duddu2025trucey}
  & Workplace negotiation & \n & \p & \y & \n \\
CommCoach~\cite{wilhelm2025commcoach}
  & Managerial dialogue & \n & \p & \y & \n \\
Conv.\ Coach~\cite{wu2026conversationcoach}
  & Manager--employee talks & \y & \n & \y & \n \\
ConvoDojo~\cite{cross2026convodojo}
  & Difficult workplace talks & \n & \n & \y & \y\textsuperscript{a} \\
Rehearsal~\cite{shaikh2024rehearsal}
  & Conflict resolution & \n & \n & \y & \y \\
IMBUE~\cite{lin2024imbue}
  & Interpersonal effectiveness & \n & \n & \y & \y \\
ACE~\cite{shea2024ace}
  & Distributive bargaining & \n & \n & \n & \y \\
Maheshka et al.~\cite{maheshka2026}
  & Difficult conversations & \n & \p & \y & \n\textsuperscript{b} \\
Lend an Ear~\cite{kumar2026lendanear}
  & Empathic support & \n & \n & \y & \y\textsuperscript{c} \\
CARE~\cite{louie2026care}
  & Counseling skills & \n & \n & \n & \y \\[4pt]
\midrule
\textbf{Prelude (ours)}
  & \textbf{High-stakes workplace} & \textbf{\y} & \textbf{\y} & \textbf{\y} & \textbf{\y} \\
\bottomrule
\end{tabular}

\vspace{4pt}
{\scriptsize
\textsuperscript{a} All participants used the full system in the second (new) scenario; performance analysis $n\!=\!113$.\\
\textsuperscript{b} Follow-up measures the same intended real-life conversation, not a different scenario.\\
\textsuperscript{c} Sequential conversations with different partners and cases; feedback provided between conversations.
}
\end{table}

\end{document}